\documentclass[runningheads]{llncs}

\usepackage[T1]{fontenc}
\usepackage{newtxtext}
\usepackage[varvw]{newtxmath}
\usepackage{graphicx}

\usepackage{newtxtext}
\usepackage[varvw]{newtxmath}
\usepackage{graphicx}

\usepackage{times}
\usepackage[utf8]{inputenc}
\usepackage[T1]{fontenc}
\usepackage[colorlinks=true, allcolors=blue]{hyperref}
\usepackage{url}
\usepackage{booktabs}
\usepackage{amsfonts}
\usepackage{nicefrac}
\usepackage{microtype}
\usepackage[table,dvipsnames]{xcolor}
\usepackage{tabularx}
\usepackage{wrapfig}
\usepackage{mathtools}
\usepackage[algoruled,boxed,lined,noend]{algorithm2e}
\usepackage{adjustbox} 
\usepackage{float}
\usepackage{pifont}
\usepackage{subcaption}
\usepackage{enumitem}
\usepackage{bm}
\usepackage{chngcntr}
\usepackage{svg}
\usepackage{multirow}
\usepackage{placeins}
\usepackage{cleveref}
\usepackage{makecell}

\usepackage{microtype}
\usepackage{soul}
\setuldepth{foobar}

\usepackage{color}

\newcommand{\sg}{\operatorname{sg}}
\newcommand{\myparagraph}[1]{\noindent\textbf{#1}\;}
\Crefformat{figure}{Fig.~#2#1#3}

\usepackage{color}

\begin{document}

\title{Interpret Like A Radiologist: Deliberative (System 2) Inference for Medical Vision-Language Models}
\titlerunning{RADLER}

\author{Pranav Kulkarni \and
Heng Huang \and
Florence X. Doo}

\authorrunning{P. Kulkarni et al.}
\institute{Institute for Health Computing, University of Maryland, North Bethesda, MD, USA \\
\email{\{pranavk,heng\}@umd.edu; fdoo@som.umaryland.edu}}

\maketitle

\begin{abstract}
Radiologists balance rapid pattern recognition (\emph{System 1}) with deliberate analytical thinking (\emph{System 2}) to allocate effort based on findings they observe. However, existing medical vision-language models (VLMs) apply fixed computational effort to every finding without indicating which required further examination. We introduce RADLER, a deliberative energy-based inference framework that adaptively allocates effort to each finding based on its expected benefit of further computation. A conditional prior incorporates clinical dependencies, allowing co-occurring findings to influence early-exit decisions and inform subsequent predictions. Across three medical VLMs on abdominal CT, RADLER achieved comparable classification performance with 65--80\% fewer refinement steps than processing every finding. Energy selected findings that would benefit the most from refinement, but continuing may not necessarily improve their predictions. RADLER therefore improves the interpretability of medical VLMs by directing radiologists' attention towards predictions that required closer examination by the model, thereby supporting clinical triage.

\end{abstract}
\section{Introduction} \label{sec:introduction}

\begin{figure*}[!t]
    \centering
    \includegraphics[width=\textwidth]{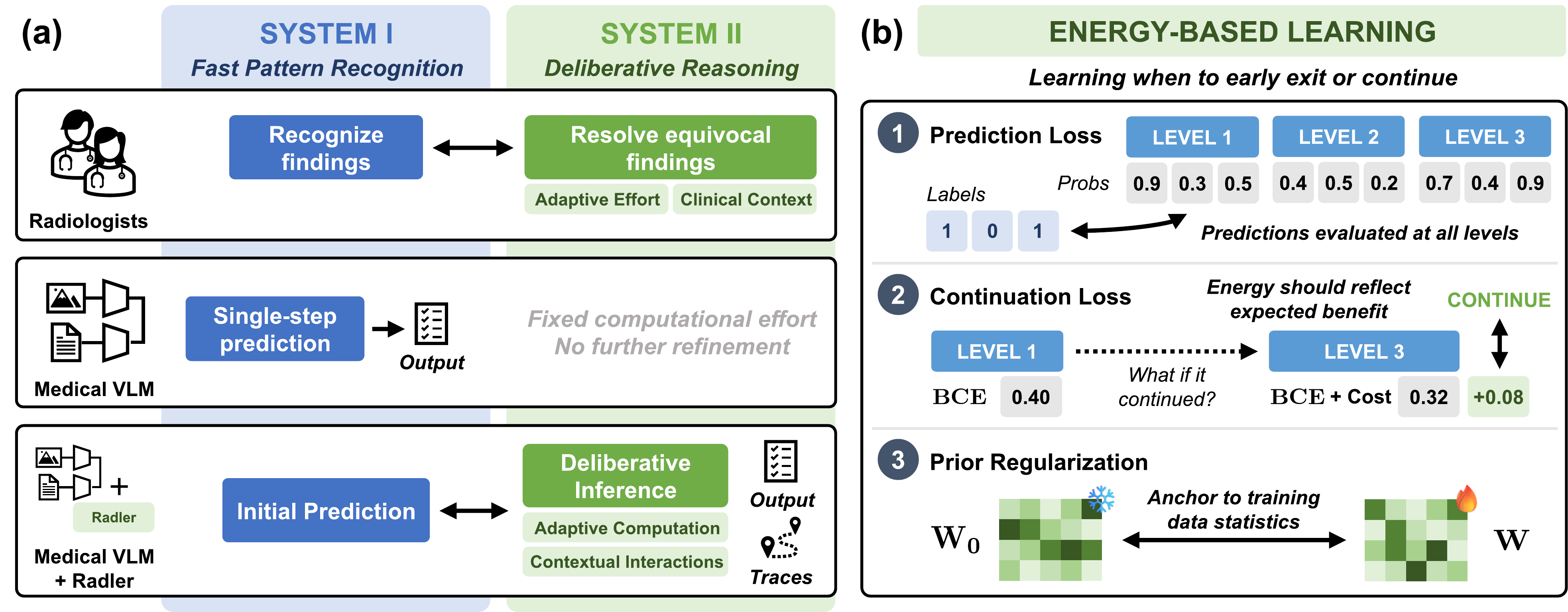}
    \caption{
        \textbf{(a)} Inspired by how radiologists balance rapid recognition and deliberation, RADLER adaptively allocates effort and incorporates clinical context for disease detection in medical VLMs.
        \textbf{(b)} Energy-based learning models the expected benefit of further computation and accounts for the cost of continuing.
    }
    \label{fig:overview}
\end{figure*}


When interpreting CT studies, radiologists adaptively allocate their time and cognitive effort based on the findings they observe. They navigate hundreds of image slices, examine anatomical structures at varying levels of detail, and integrate clinical context to resolve equivocal findings~\cite{udare2022radiologist}. This approach is consistent with the established dual-process theory of clinical reasoning: balancing rapid pattern recognition (\emph{System 1}) with deliberate analytical thinking (\emph{System 2})~\cite{kahneman2011thinking,van2017radiologists}. Although existing medical vision-language models (VLMs) have demonstrated strong performance in disease detection across entire CT volumes~\cite{radford2021learning,blankemeier2026merlin,hamamci2026generalist,wald2025comprehensive}, they rely on a fixed, single-step inference process that applies the same computational effort to every finding. 

Presenting radiologists with many predictions without indicating which needed closer review provides limited support for clinical triage, leaving them with an inefficient binary choice: either manually verify each prediction, which reduces any time-saving benefits of AI, or blindly accept predictions, which can allow errors to propagate~\cite{gaube2021ai}. As medical imaging volumes continue to outpace the growth of the radiology workforce, improving how AI systems direct human attention is just as important as improving prediction accuracy~\cite{smith2025projected,zamani2026us,ashraf2023incidence}. As a result, there is growing interest among researchers to model an analogous reasoning process that adaptively allocates effort to individual findings and integrates clinical context during inference (\Cref{fig:overview}a). 

Adaptive computation addresses this limitation by allocating computational effort to each finding based on its need for further computation. Previous studies have explored early-exit networks that use auxiliary classifiers to make predictions at intermediate levels, allowing easier samples to terminate early and assigning additional effort for more challenging ones. These early-exit decisions are often determined by pre-defined confidence and prediction consistency thresholds~\cite{huang2017multi,xin2020deebert,zhou2020bert,gao2023f,doo2025trustworthy,byun2026adaptive}, while other methods instead learn when to stop by modeling exit probabilities~\cite{graves2016adaptive,banino2021pondernet,yin2022vit}. However, better calibrated exits can yield a worse trade-off between classification performance and computational cost. Recent work shows that accounting for the cost of further computation~\cite{regol2024jointly} and anticipated benefit of doing so~\cite{kubaty2025rethinking} are necessary for reliable exit decisions. Energy-based learning~\cite{lecun2006tutorial,lecun2022path} provides one way to represent this benefit by assigning a compatibility score between an input and a candidate prediction, with lower energy indicating greater compatibility. Energy scores derived from classifiers have previously been used for out-of-distribution (OOD) detection~\cite{liu2020energy} and routing inputs between language models~\cite{akbari2022lang}. This motivates learning an energy score for adaptive inference that accounts for the expected benefit and cost of continuing (\Cref{fig:overview}b).

Integrating these concepts into medical VLMs presents two main challenges. First, a deliberative model must use information obtained at the current level to determine whether further computation is justified. This is challenging because visual encoders process the entire CT into a fixed representation. While early-exiting vision transformers have been studied~\cite{yin2022vit,byun2026adaptive}, they focus on reducing inference cost rather than adaptively refining representations for each finding. Second, clinical dependencies provide a crucial signal: findings are not independent and the presence of one finding can increase the likelihood of another. In clinical practice, this knowledge can influence both diagnostic expectations and the cognitive effort allocated to confirming them. For example, identifying cirrhosis not only increases the likelihood of ascites but also provides supporting context for evaluating it. Prior work has used co-occurrence graphs~\cite{chen2020label,chen2019multi} and logit refinement~\cite{li2026bcp,gogineni2026c} to incorporate such relationships into predictions. We therefore posit that clinical context should influence both predictions and early-exit decisions because evidence from how strongly a finding is supported by expected co-occurring findings can change whether further computation is warranted. Making these interactions visible would also direct radiologists' attention to predictions the model examined more closely.

\begin{figure*}[!t]
    \centering
    \includegraphics[width=\textwidth]{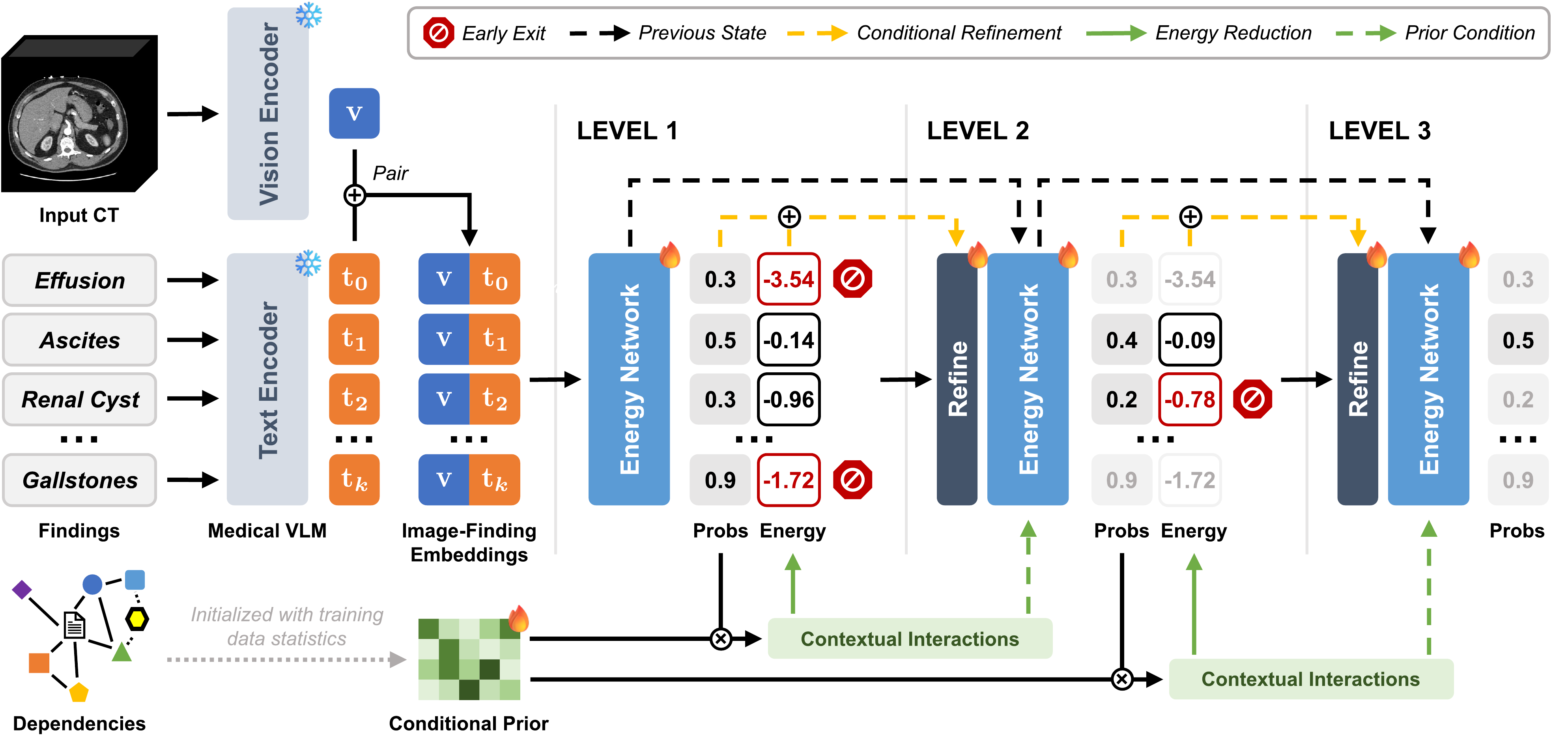}
    \caption{
        RADLER adaptively refines visual features and predictions, enabling every finding to either exit early or continue further. Contextual interactions from the learned conditional prior influence exit decisions at each level and inform predictions at subsequent levels.
    }
    \label{fig:method}
\end{figure*}

To that end, we introduce RADLER, a deliberative energy-based inference framework that extends medical VLMs with adaptive computation and clinical dependencies for disease detection (\Cref{fig:method}). RADLER sequentially refines visual features and predictions across three levels, allowing every finding from the same CT study to either exit early or continue independently of others. These exit decisions are modeled through energy scores that represent the expected decrease in prediction loss after accounting for the refinement cost. A learnable conditional prior incorporates clinical context and enables predictions from related findings to influence exit decisions and inform subsequent predictions.

We evaluate RADLER for abdominal CT disease detection across three pre-trained 3D CT VLMs. RADLER achieves comparable classification performance with 65--80\% fewer refinement steps per finding that processing every finding through all three levels. We also show that energy identifies findings with the most benefit from further refinement, but continuing did not consistently improve their predictions. Moreover, studies with greater pathology burden are more likely to receive additional effort. Making such early-exit decisions and how clinical context influences them visible improves the interpretability of medical VLMs and supports clinical triage.
\section{Methods} \label{sec:methods}

\subsection{Refinement through Adaptive Inference} \label{sec:methods-adaptive}

RADLER adaptively allocates effort for each finding within a CT study. Let $\tilde{\mathbf{v}}_{i}, \tilde{\mathbf{t}}_{k} \in \mathbb{R}^d$ denote the frozen VLM embeddings for CT volume $i$ and finding $k \in \{1, \dots, K\}$, where $K$ is the number of findings. We apply separate visual and text adapters, producing $\mathbf{v}_{i}, \mathbf{t}_{k} \in \mathbb{R}^d$. Each image-finding pair $\mathbf{x}_{i,k} = (\mathbf{v}_{i}, \mathbf{t}_{k})$ is processed independently through at most three levels. We simplify the notation here by dropping subscripts $i,k$.

At each level $l$, an energy network outputs a prediction logit $z^{(l)}$ and a mean logit $\mu^{(l)}$. We derive the energy score $e^{(l)}$ using both logits (see~\Cref{sec:methods-energy}). At the first two levels, the energy score reflects the expected benefit of further computation and determines early-exit decisions. We define the exit confidence as follows:
\begin{equation}
    \delta^{(l)} = \frac{\theta^{(l)} - e^{(l)}}{m},\quad
    l \in \{1,2\}
\end{equation}
Here, the energy margin $m=0.75$ defines the exit thresholds $\theta^{(1)}=-2m$ and $\theta^{(2)}=-m$. We set a lower threshold at the first level to require greater confidence for early exiting. A finding exits early if $\delta^{(l)}>0$; otherwise, it continues to level $l+1$. Findings that reach the final level terminate without another threshold, and the final prediction is determined by the probability from the level at which the finding exited.

When a finding continues, a conditional SwiGLU~\cite{shazeer2020glu} network computes a visual update $\Delta\mathbf{v}^{(l+1)}$ based on the current visual embedding $\mathbf{v}^{(l)}$, the finding-text embedding $\mathbf{t}$, and the detached prediction $z^{(l)}$ and exit confidence $\delta^{(l)}$ values. The subsequent energy network uses this update as its visual input, along with the finding-text embedding, the detached prediction logit, and the prior condition (see~\Cref{sec:methods-context}). For further refinement, we carry forward the visual embedding as follows:
\begin{equation}
    \mathbf{v}^{(l+1)} = \mathbf{v}^{(l)} + \Delta \mathbf{v}^{(l+1)},\quad
    \mathbf{v}^{(1)} = \mathbf{v}_{i}
\end{equation}
Rather than predicting logits from scratch, the deeper energy networks similarly refine the prediction by carrying forward previous logits and applying a learned residual update:
\begin{equation}
    z^{(l+1)} = \sg(z^{(l)}) + b \tanh\Bigl(\tfrac{\Delta z^{(l)}}{b}\Bigl),\quad 
    \mu^{(l+1)} = \sg(\mu^{(l)}) + \Delta \mu^{(l)}
\end{equation}
Here, $\sg(\cdot)$ denotes the stop-gradient operation. We use soft-capping~\cite{team2024gemma,bello2016neural} to bound the prediction logit update by $b=0.5$, limiting how much a single refinement step can change the prediction.

\subsection{Energy-Based Learning} \label{sec:methods-energy}

Suppose two findings have the same predicted probability at the first level. One prediction may improve with further computation, while the other may remain unchanged or possibly worsen. Adaptive inference needs to account for these differences for reliable early-exit decisions. RADLER trains an energy score that reflects an expected decrease in binary cross-entropy (BCE) and accounts for the cost of continuing. We construct the logits for the negative- and positive-class candidates as follows:
\begin{equation}
    z_{0}^{(l)} = \mu^{(l)} - \tfrac{1}{2}\sg(z^{(l)}),\quad
    z_{1}^{(l)} = \mu^{(l)} + \tfrac{1}{2}\sg(z^{(l)})
\end{equation}
Following the Helmholtz free energy formulation~\cite{lecun2006tutorial}, we propose the class-weighted free energy $F^{(l)}$ that scales candidate logits with weights $\beta_0,\beta_1 \in \mathbb{R}^{+}$. We then compute the energy score $e^{(l)}$ as follows:
\begin{equation} \label{eq:methods-energy}
    F^{(l)} = -\log\bigl(e^{\beta_{0} z_{0}^{(l)}} + e^{\beta_{1} z_{1}^{(l)}}\bigr),\quad
    e^{(l)} = F^{(l)} - \sg(r^{(l)})
\end{equation}
where $r^{(l)}$ denotes the energy reduction term, derived from clinical dependencies to influence early-exit decisions (see~\Cref{sec:methods-context}). We set $\beta_{0} = 0.25$ and $\beta_{1} = 1$ to decrease the contribution of large negative-class logits, given the greater prevalence of negative findings in imbalanced medical imaging datasets. We analyze two properties that motivate this free energy formulation.

\subsubsection{Dependence on Candidate Logits}
Although free energy is unbounded over $\mathbb{R}^2$, we can establish exact bounds relative to the maximum weighted logit:
\begin{equation}
    -\max(\beta_{0} z_{0}^{(l)}, \beta_{1} z_{1}^{(l)}) - \log2 \leq F^{(l)} < -\max(\beta_{0} z_{0}^{(l)}, \beta_{1} z_{1}^{(l)})
\end{equation}
As the difference between the weighted logits increases, free energy is increasingly dependent on the dominant candidate logit and its class weight:
\begin{equation}
    \lim_{\Delta \to \infty} \bigl(F^{(l)} + \max(\beta_{0} z_{0}^{(l)}, \beta_{1} z_{1}^{(l)})\bigr) = 0,\quad
    \Delta = \lvert \beta_{0} z_{0}^{(l)} - \beta_{1} z_{1}^{(l)} \rvert
\end{equation}

To isolate the effect of class weighting, consider the negative-dominant state $[S,0]$ and positive-dominant state $[0,S]$ where $S > 0$. Both states have identical binary entropy, and when $\beta_{0} = \beta_{1}$, identical free energy. For $\beta_{0} \neq \beta_{1}$, let $S_{-}^{*}$ and $S_{+}^{*}$ denote the negative- and positive-class logit magnitudes required to reach the threshold $\theta^{(l)} < -\log2$:
\begin{equation}
    \frac{S_{-}^*}{S_{+}^*} = \frac{\beta_{1}}{\beta_{0}}
\end{equation}
Free energy is less than $\theta^{(l)}$ when $S > S_{-}^*$ for the negative-dominant and when $S > S_{+}^*$ for the positive-dominant state. Importantly, setting $\theta^{(l)} < -\log2$ ensures both boundary magnitudes are positive, and both states satisfy a threshold of at least $-\log2$ for every $S > 0$. With $\beta_{0} = 0.25$ and $\beta_{1} = 1$, the negative-class logit must be four times as large as the positive-class logit to yield the same free energy, thereby making early-exit decisions less sensitive to large negative-class logits.

\subsubsection{Dependence on Mean Logit}
Two findings with the same prediction logit $z^{(l)}$ can have different free energies because the mean logit $\mu^{(l)}$ shifts both candidate logits without changing the predicted probability. At fixed $z^{(l)}$, we characterize the change in free energy  with respect to the mean logit as follows:
\begin{equation}
    \frac{\partial F^{(l)}}{\partial \mu^{(l)}} = -(\beta_{0} w_{0}^{(l)} + \beta_{1} w_{1}^{(l)}),\quad
    w_{j} = \frac{e^{\beta_{j} z_{j}^{(l)}}}{e^{\beta_{0} z_{0}^{(l)}}+e^{\beta_{1} z_{1}^{(l)}}},\quad
    j \in \{0,1\}
\end{equation}
The derivative approaches $-\beta_{0}$ when the weighted negative-class term dominates and $-\beta_{1}$ when the weighted positive-class term dominates. For $\beta_{0} < \beta_{1}$, increasing the mean logit decreases free energy more slowly in the former case. This behavior lets us train an energy score that models the expected benefit of further computation.

\subsection{Modeling Clinical Dependencies} \label{sec:methods-context}

We use a learnable conditional prior matrix to incorporate clinical dependencies. Rather than relying on a symmetric co-occurrence matrix, which measures how frequently two findings co-occur, we model directional conditional probabilities to learn how the presence of one finding supports another. The conditional prior is applied in two ways: first, as an \emph{energy reduction} term at each level that influences early-exit decisions, and then as a \emph{prior condition} that informs predictions at deeper levels. Importantly, findings that exit early still provide contextual support to findings that continued.

We parameterize the conditional prior as a learnable logit matrix $\mathbf{W} \in \mathbb{R}^{K \times K}$ and initialized with conditional probability logits derived from the training dataset. To prevent self-biasing, we apply an off-diagonal mask matrix $\mathbf{M} = \mathbf{1} - \mathbf{I}_{k}$, and then define the conditional probability matrix $\mathbf{P} \in [0,1]^{K \times K}$ as follows:
\begin{equation}
    \mathbf{P} = \sigma(\mathbf{W}) \odot \mathbf{M}
\end{equation}
where $P_{j,k}$ denotes the conditional probability of finding $k$ given finding $j$. 

\subsubsection{Energy Reduction}
The energy reduction term $\mathbf{r}_{i}^{(l)} \in \mathbb{R}^K$ decreases a finding's energy score based on the current predictions of related findings, as shown in \Cref{eq:methods-energy}:
\begin{equation}
    \mathbf{r}_{i}^{(l)} = \bigl(\tfrac{m}{K-1}\bigr) \cdot \sg(\mathbf{p}_{i}^{(l)})\mathbf{P}
\end{equation}
where $\mathbf{p}_{i}^{(l)} = \sigma(\mathbf{z}_{i}^{(l)}) \in [0,1]^K$ denotes the predicted probabilities. We normalize energy reduction to scale its magnitude relative to the energy margin $m$.

\subsubsection{Prior Condition}
The prior condition $\mathbf{c}_{i}^{(l)} \in \mathbb{R}^K$ is provided as an additional input to the energy network, allowing previous predictions of related findings to influence subsequent predictions before early-exit decisions:
\begin{equation}
    \tilde{\mathbf{c}}_{i}^{(l)} = \sg(\mathbf{p}_{i}^{(l-1)}) (\mathbf{W} \odot \mathbf{M}),\quad
    \mathbf{c}_{i}^{(l)} = \bigl( \tilde{\mathbf{c}}_{i}^{(l)} - \tfrac{1}{K} \sum\nolimits_{k=1}^{K} \tilde{c}_{i,k}^{(l)} \cdot \mathbf{1} \bigr) \odot \mathbf{w}_{\mathrm{prior}}
\end{equation}
where $\mathbf{w}_{\mathrm{prior}}$ denotes a learnable feature scale. We mean-center the prior condition to normalize each finding's contribution relative to study-level average.

\subsection{Training Objective}

We train RADLER to balance classification performance and computational cost by learning energy scores that reflect the expected benefit of further computation. During training, every image-finding pair $\mathbf{x}_{i,k}$ continues across all three levels. This improves training stability in deeper levels and allows early-exit decisions to be supervised by how refinement changes prediction loss. We define the training objective as follows:
\begin{equation}
    \mathcal{L} = \mathcal{L}_{\mathrm{pred}} + 0.01 \mathcal{L}_{\mathrm{cont}} + \mathcal{L}_{\mathrm{prior}} 
\end{equation}

\myparagraph{Prediction Loss}
At each level, we compute the BCE between the predicted probability $p_{i,k}^{(l)}$ and label $y_{i,k}$. The prediction loss is defined as the equally weighted average of mean BCE across the three levels:
\begin{equation}
    \mathcal{L}_{\mathrm{pred}} = \tfrac{1}{3} \sum\nolimits_{l=1}^{3} \mathbb{E}_{i,k}\bigl[\mathrm{BCE}(y_{i,k}, p_{i,k}^{(l)})\bigr]
\end{equation}

\subsubsection{Continuation Loss}
We define the \emph{advantage} of continuing as the decrease in BCE after including a fixed cost $\kappa \in \mathbb{R}$ for every subsequent level reached:
\begin{equation}
    A_{i,k}^{(l)} = \sg\bigl(\mathrm{BCE}(y_{i,k}, p_{i,k}^{(l)}) - \min\nolimits_{j} \bigl\{\mathrm{BCE}(y_{i,k}, p_{i,k}^{(j)}) + (j - l)\kappa \bigr\}\bigr)
\end{equation}
The cost penalizes further computation when it provides only a margin improvement in prediction error. We consider both deeper levels when computing the advantage because a finding may require more than one refinement step before its prediction improves. 

Since a positive advantage justifies continuing, we supervise early-exit decisions by minimizing the squared error between the exit confidence $\delta_{i,k}^{(l)}$ and the negative of the cost-normalized advantage:
\begin{equation}
    \mathcal{L}_{\mathrm{cont}} = \frac{1}{2} \sum_{l=1}^{2} 
    \frac{\mathbb{E}_{i,k}\bigl[w_{i,j}^{(l)}\bigl(\delta_{i,k}^{(l)} + \tfrac{1}{\kappa} A_{i,k}^{(l)}\bigr)^{2}\bigr]}{\mathbb{E}_{i,k}\bigl[w_{i,j}^{(l)}\bigr]},\quad
    w_{i,j}^{(1)} = 1,\quad
    w_{i,j}^{(2)} = \sg(\sigma(-\delta_{i,k}^{(1)}))
\end{equation}
At each exit decision, the squared error for each finding is weighted by the probability of reaching that decision during inference. All findings reach the first exit decision, so their errors are equally weighted. At the second exit decision, findings that are more likely to continue from the first level contribute more to the loss.

\subsubsection{Prior Regularization}
The learnable conditional prior matrix $\mathbf{W}$ is regularized via $L_2$ penalty, which anchors the learned probabilities to training data statistics. Let $\mathbf{W}_0 \in \mathbb{R}^{K \times K}$ be the initial conditional probability logits:
\begin{equation}
    \mathcal{L}_{\mathrm{prior}} = \tfrac{1}{K^2} \lVert \mathbf{P} - \mathbf{P}_0 \rVert_F^2,\quad \text{where}\ 
    \mathbf{P}_0 = \sigma(\mathbf{W}_0)\odot\mathbf{M}
\end{equation}
\section{Experimental Results} \label{sec:results}

\subsection{Experimental Setup}

\myparagraph{Datasets}
We train and evaluate RADLER using 25,280 abdominal CT studies from the Merlin dataset~\cite{blankemeier2026merlin}. Each study is labeled for the presence of up to 30 abdominal findings. We use the official training and validation splits, comprising 15,180 and 5,018 studies, respectively, and evaluate performance on 5,082 CTs from the held-out test set. External validation of early-exit decisions includes three abdominal CT datasets (Abdomen-CT-1K~\cite{ma2021abdomenct}, LiTS~\cite{bilic2023liver}, and KiTS~\cite{heller2019kits19}) and the CT-RATE~\cite{hamamci2026generalist} chest CT dataset. We use the official CT-RATE validation split as the test set~\cite{wald2025comprehensive}. Missing and uncertain labels are excluded during training.

\subsubsection{Implementation}
We first extract visual and finding-text embeddings $\mathbf{v}_{i},\mathbf{t}_{k}$ using the frozen medical VLM, and then train RADLER for 50 epochs with a batch size of 64 using the AdamW optimizer~\cite{loshchilov2017decoupled}, an initial learning rate of $1 \times 10^{-4}$, and a cosine learning rate schedule. The MLP networks are implemented with embedding dimension $d=512$ and hidden dimension $h=256$. The learnable scale vector $\mathbf{w}_{\text{prior}}$ is initialized with a constant value of $0.1$. We apply random Gaussian noise ($\sigma=0.02$) and feature dropout ($p=0.2$) during training. All models are implemented using PyTorch and MONAI~\cite{cardoso2022monai}, and trained on a NVIDIA L40S GPU with mixed-precision for about 10 minutes. Our code is available at: \url{https://github.com/itspranavk/Deliberative-MedVLM}.

\subsubsection{Evaluation Metrics}
We compute the area under the receiver operating characteristic curve (AUC) and average precision (AP) for each finding, and report their unweighted means across the 30 findings. Calibration and prediction error are measured using the Expected Calibration Error (ECE) and Brier score, respectively. We quantify the observed benefit of refinement as $\Delta\text{BCE}$, defined as the difference in BCE before and after a refinement step. Missing and uncertain labels are excluded from evaluation. We compute 95\% confidence intervals using 1,000 bootstrapping iterations with replacement.

\subsection{Deliberative Energy-Based Inference}

\begin{table}[!t]
    \centering
    \caption{
        Classification performance and early-exit decisions on the Merlin test set. The best and second-best results are shown in bold and underlined, respectively.
    }
    \label{tab:results-classification}
    \setlength{\tabcolsep}{5pt}
    \scriptsize
    \begin{tabular}{ll cccc ccc c}
        \toprule
        \multirow{2}{*}[-2pt]{\textbf{Model}}
        & \multirow{2}{*}[-2pt]{\textbf{Method}}
        & \multicolumn{4}{c}{\textbf{Performance}}
        & \multicolumn{3}{c}{\textbf{Exit Distribution}}
        & \multirow{2}{*}[-2pt]{\makecell{\textbf{Mean}\\\textbf{Depth}}} \\
        \cmidrule(lr){3-6} \cmidrule(lr){7-9}
        & & \textbf{AUC} $\uparrow$
        & \textbf{AP} $\uparrow$
        & \textbf{ECE} $\downarrow$
        & \textbf{Brier} $\downarrow$
        & \textbf{L1} & \textbf{L2} & \textbf{L3} & \\
        \midrule
        \multirow{5}{*}{Merlin}
        & Zero-shot & 0.822 & 0.613 & 0.299 & 0.214 & -- & -- & -- & -- \\
        & Linear probe & 0.844 & 0.621 & 0.044 & 0.076 & -- & -- & -- & -- \\
        & Fixed depth (L1)
        & 0.863 & 0.671 & \textbf{0.029} & \textbf{0.070}
        & 100.0\% & 0.0\% & 0.0\% & 1.00 \\
        & Full depth (L3)
        & \textbf{0.864} & \underline{0.672} & 0.034 & 0.071
        & 0.0\% & 0.0\% & 100.0\% & 3.00 \\
        \cmidrule{2-10}
        & \cellcolor{cyan!10}RADLER
        & \underline{0.863} & \textbf{0.672} & \underline{0.032} & \underline{0.071}
        & 52.1\% & 25.4\% & 22.5\% & 1.70 \\
        \midrule
        \multirow{5}{*}{COLIPRI}
        & Zero-shot & 0.729 & 0.503 & 0.315 & 0.261 & -- & -- & -- & -- \\
        & Linear probe & 0.750 & 0.502 & 0.029 & 0.097 & -- & -- & -- & -- \\
        & Fixed depth (L1)
        & \textbf{0.802} & \textbf{0.565} & \textbf{0.005} & \textbf{0.083}
        & 100.0\% & 0.0\% & 0.0\% & 1.00 \\
        & Full depth (L3)
        & 0.797 & 0.560 & 0.010 & 0.083
        & 0.0\% & 0.0\% & 100.0\% & 3.00 \\
        \cmidrule{2-10}
        & \cellcolor{cyan!10}RADLER
        & \underline{0.799} & \underline{0.563} & \underline{0.006} & \underline{0.083}
        & 68.8\% & 22.9\% & 8.2\% & 1.39 \\
        \midrule
        \multirow{5}{*}{CT-CLIP}
        & Zero-shot & 0.537 & 0.336 & 0.334 & 0.278 & -- & -- & -- & -- \\
        & Linear probe & 0.541 & 0.347 & 0.023 & 0.119 & -- & -- & -- & -- \\
        & Fixed depth (L1)
        & \textbf{0.658} & \underline{0.415} & \textbf{0.011} & \textbf{0.110}
        & 100.0\% & 0.0\% & 0.0\% & 1.00 \\
        & Full depth (L3)
        & 0.652 & 0.413 & 0.013 & 0.111
        & 0.0\% & 0.0\% & 100.0\% & 3.00 \\
        \cmidrule{2-10}
        & \cellcolor{cyan!10}RADLER
        & \underline{0.658} & \textbf{0.416} & \underline{0.012} & \underline{0.110}
        & 50.1\% & 45.1\% & 4.8\% & 1.55 \\
        \bottomrule
    \end{tabular}
\end{table}

\myparagraph{Classification Performance} 
We first evaluate whether RADLER preserves overall classification performance on the Merlin test set. We consider three medical VLM backbones (Merlin~\cite{blankemeier2026merlin}, COLIPRI~\cite{wald2025comprehensive}, CT-CLIP~\cite{hamamci2026generalist}), and compare RADLER with zero-shot classification and a linear probe on each backbone. For zero-shot classification, we use the positive and negative finding prompts from Merlin. To evaluate the impact of deliberative inference, we train two RADLER variants separately: the \emph{fixed depth} variant returns the first prediction for every finding without refinement, and the \emph{full depth} variant continues every finding through the final level without early exiting. 

RADLER outperforms both zero-shot classification and linear probe on all three backbones (\Cref{tab:results-classification}). Compared to the full depth variant, it achieves comparable performance with 65--80\% fewer refinement steps per finding. However, adaptive inference yields limited improvement in AUC and AP compared to the fixed depth variant. In fact, both ECE and Brier score slightly increase with further computation. This suggests that while RADLER can adaptively allocate effort to every finding, the first level accounts for the observed performance improvement over baselines. Whether continuing yields any meaningful improvement warrants further analysis.

\begin{figure}[!t]
    \centering
    \includegraphics[width=\linewidth]{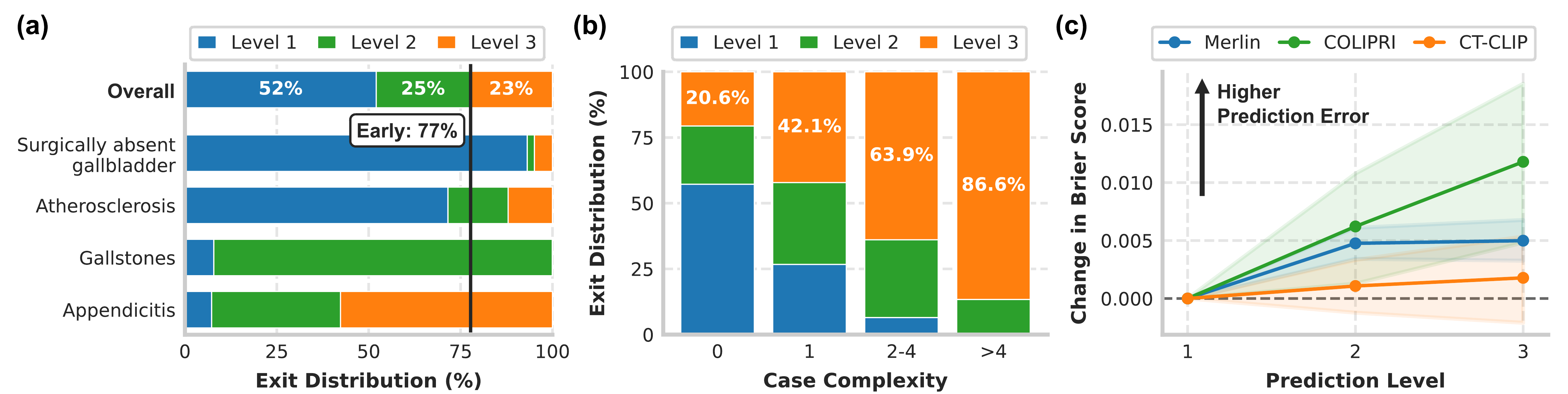}
    \caption{
        \textbf{(a)} With Merlin, RADLER adaptively allocates effort across findings. 
        \textbf{(b)} Studies with greater pathology burden are less likely to exit early. 
        \textbf{(c)} Brier scores increase with refinement relative to first-level predictions across all three VLMs.
    }
    \label{fig:results-adaptive}
\end{figure}

\subsubsection{Adaptive Inference}
We then explore the early-exit decisions of findings within a CT study. We define the early-exit rate as the proportion of findings that exit before the final level. Merlin had an early-exit rate of 77.5\%, compared to 91.8\% and 95.2\% for COLIPRI and CT-CLIP, respectively (\Cref{tab:results-classification}). The mean exit depth ranged from 1.39 with COLIPRI to 1.70 with Merlin. We show that exit decisions also varied substantially by findings (\Cref{fig:results-adaptive}a). With the Merlin VLM, for example, predictions for surgically absent gallbladder exited at the first level in 93.1\% of studies, whereas appendicitis predictions reached the final level in 57.7\% of studies. Although most findings exited early, 97.1\% and 96.4\% of studies had at least one finding that reached the final level with Merlin and COLIPRI, respectively, compared to only 52.8\% with CT-CLIP.

We further explore early-exit decisions at the study level. We define case complexity as the number of positive findings as a proxy for clinical burden, grouping studies with 0, 1, 2--4, and $>4$ positive findings. With the Merlin VLM, the proportion of studies reaching the final level increases with case complexity, from 20.6\% in studies with no positive findings to 86.6\% in studies with more than four positive findings (\Cref{fig:results-adaptive}b). We similarly observe this increase with case complexity in both COLIPRI (4.0\% to 18.0\%) and CT-CLIP (8.6\% to 41.9\%). Our results suggest that RADLER is more likely to allocate additional effort to studies with greater case complexity. 


We evaluate how early-exit rates generalize under distributional shift using the Merlin VLM (\Cref{fig:results-ablation}b). On LiTS, 23.7\% of findings reached the final level, compared to 22.5\% on Merlin. Despite similar overall early-exit rates, the effort similarly varied by finding. For example, biliary ductal dilation reached the final level in 21.4\% of LiTS studies, compared to 36.0\% on Merlin. In contrast, fewer findings reached the final level on Abdomen-CT-1K (19.6\%) and KiTS (15.8\%). The exit distribution changes the most with CT-RATE. Only 13.2\% of findings reached the final level, although 91.2\% of studies still had at least one finding that reached it. 

\subsubsection{Impact of Adaptive Refinement on Predictions}
We compare how predictions for the same findings change with each refinement step, grouping findings by the level at which they exited. For findings that received further computation, the Brier score increased consistently with every refinement step across all three VLMs (\Cref{fig:results-adaptive}c). ECE initially worsened with the first refinement step, but both Merlin and CT-CLIP improved calibration error with their second step. Similarly, AUC initially decreased with Merlin's first refinement step but remained largely unchanged with the second. Both COLIPRI and CT-CLIP improved AUC with further computation. Our results suggest that RADLER allocates more effort to studies with greater pathology burden, yet the continuing may not yield meaningful improvements in performance. We therefore ask two questions: does energy select findings that would benefit from further computation? How much of that benefit is \emph{actually} realized when those findings continue?

\subsection{Energy and Expected Benefit of Further Computation} 
\begin{table}[!t]
    \centering
    \caption{
        Observed refinement benefit on the Merlin test set. $\Delta\mathrm{BCE}$ is reported in units of $10^{-2}$. The best and second-best results are shown in bold and underlined, respectively.
    }
    \label{tab:results-refinement-benefit}
    \setlength{\tabcolsep}{5pt}
    \scriptsize
    \begin{tabular}{ll ccc ccc}
        \toprule
        \multirow{2}{*}[-2pt]{\textbf{Model}}
        & \multirow{2}{*}[-2pt]{\textbf{Method}}
        & \multicolumn{3}{c}{\textbf{L1}}
        & \multicolumn{3}{c}{\textbf{L2}} \\
        \cmidrule(lr){3-5} \cmidrule(lr){6-8}
        & & \textbf{Available} $\uparrow$
        & \textbf{Captured} $\uparrow$
        & {$\bm{\Delta\mathrm{BCE}}$} $\uparrow$
        & \textbf{Available} $\uparrow$
        & \textbf{Captured} $\uparrow$
        & {$\bm{\Delta\mathrm{BCE}}$} $\uparrow$ \\
        \midrule
        \multirow{4}{*}{Merlin} & Random
        & 16.0\% & 23.8\% & $\bm{-0.672}$
        & 44.0\% & 44.2\% & $-0.184$ \\
        & Calibrated entropy
        & \underline{52.3\%} & \underline{84.7\%} & $-0.800$
        & \underline{47.2\%} & \underline{63.3\%} & \textbf{0.019} \\
        & Study-level energy
        & 26.9\% & 39.8\% & \underline{$-0.723$}
        & 41.7\% & 47.4\% & \underline{$-0.107$} \\
        \cmidrule{2-8}
        & \cellcolor{cyan!10}RADLER
        & \textbf{53.0\%} & \textbf{84.8\%} & $-0.860$
        & \textbf{47.9\%} & \textbf{63.4\%} & $-0.234$ \\
        \midrule
        \multirow{4}{*}{COLIPRI} & Random
        & 23.6\% & 13.6\% & $\bm{-0.013}$
        & 33.8\% & 11.9\% & $\bm{-0.401}$ \\
        & Calibrated entropy
        & \underline{41.8\%} & \underline{39.3\%} & $-0.384$
        & 35.8\% & 10.6\% & \underline{$-0.839$} \\
        & Study-level energy
        & 12.8\% & 7.5\% & \underline{$-0.037$}
        & \underline{36.9\%} & \underline{15.0\%} & $-1.032$ \\
        \cmidrule{2-8}
        & \cellcolor{cyan!10}RADLER
        & \textbf{49.1\%} & \textbf{51.6\%} & $-0.504$
        & \textbf{44.3\%} & \textbf{18.5\%} & $-1.786$ \\
        \midrule
        \multirow{4}{*}{CT-CLIP} & Random
        & 23.8\% & 27.8\% & $-0.131$
        & 41.0\% & 9.7\% & \textbf{0.124} \\
        & Calibrated entropy
        & \underline{45.8\%} & \underline{66.0\%} & \underline{$-0.130$}
        & \underline{41.6\%} & \underline{10.0\%} & \underline{$-0.009$} \\
        & Study-level energy
        & 28.7\% & 40.5\% & $\bm{-0.016}$
        & 37.2\% & 9.7\% & $-0.354$ \\
        \cmidrule{2-8}
        & \cellcolor{cyan!10}RADLER
        & \textbf{47.2\%} & \textbf{71.2\%} & $-0.132$
        & \textbf{48.9\%} & \textbf{17.4\%} & $-0.173$ \\
        \bottomrule
    \end{tabular}
\end{table}

During inference, RADLER uses the energy score of each finding to determine whether it receives further computation. At each exit decision, we compare RADLER with three baselines: calibrated entropy, maximum study-level energy, and random continuation. For calibrated entropy, we fit a separate temperature for each exit decision on the validation set. To isolate the effect of early-exit decisions, each baseline selects from the same set of findings that reached that decision with RADLER.

RADLER outperforms all baselines by capturing a greater proportion of the positive advantage available within the same set of findings across every VLM backbone (\Cref{tab:results-refinement-benefit}). With COLIPRI, 49.1\% and 44.3\% of the findings selected by RADLER had a positive advantage at the first and second exit decisions, respectively, compared to 41.8\% and 35.8\% for calibrated entropy. At the first exit decision, RADLER captured 51.6\% of the available positive advantage, compared to only 39.3\% for calibrated entropy. This indicates that energy identifies findings that are expected to benefit from further computation at every early-exit decision.

Despite selecting a greater proportion of findings with positive advantage, RADLER did not consistently improve performance across medical VLMs. For findings with positive advantage, RADLER substantially improved prediction loss compared to baselines. With COLIPRI, for example, the mean $\Delta\mathrm{BCE}$ at the second exit decision was 0.045, compared to 0.034 for calibrated entropy. However, these gains were largely offset by increase in prediction loss for findings with negative advantage. At COLIPRI's second exit decision, mean $\Delta\mathrm{BCE}$ decreased to -0.018 for RADLER and -0.008 for calibrated entropy. This demonstrates a broader challenge when modeling the expected benefit of further computation: RADLER can select findings that would benefit the most from refinement, but this does not necessarily translate into better performance during inference.

\subsection{Role of Contextual Interactions}

\begin{figure}[!t]
    \centering
    \includegraphics[width=\linewidth]{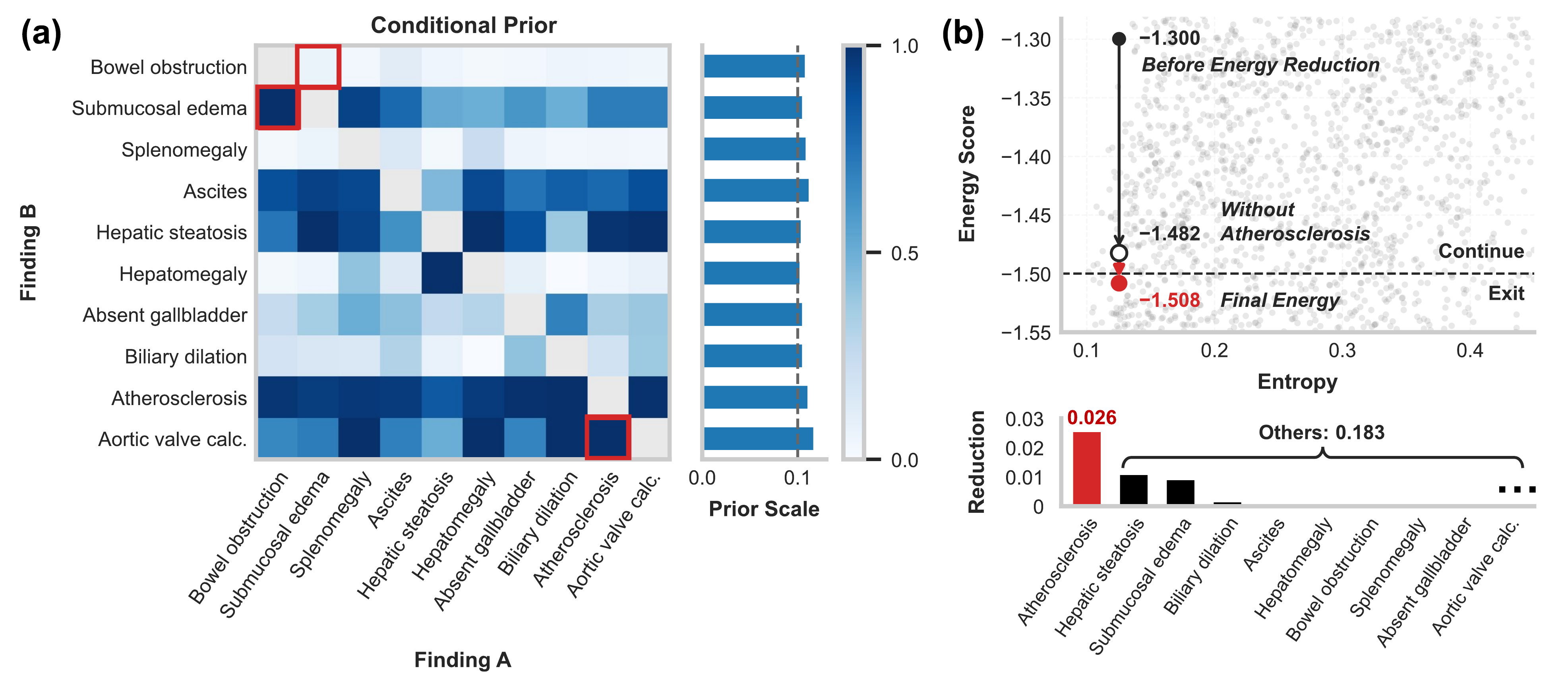}
    \caption{
        \textbf{(a)} Learned conditional prior and feature scales. Relationships discussed in text are highlighted in red. 
        \textbf{(b)} The contextual interaction from atherosclerosis reduces the energy score of aortic valve calcification below the first exit threshold.
    }
    \label{fig:results-context}
\end{figure}

We explore how contextual interactions influence early-exit decisions and inform subsequent predictions. \Cref{fig:results-context}a visualizes the learned conditional prior and feature scales. For example, the presence of bowel obstruction increases the likelihood of submucosal edema but this relationship does not hold conversely, with $P(\text{edema} \mid \text{obstruction}) \approx 0.99$ and $P(\text{obstruction} \mid \text{edema}) = 0.06$. However, the learned conditional prior remained largely unchanged relative to its initialization, and the model trained with a non-learnable prior achieved comparable classification performance and exit distribution.

We show that energy reduction increased the early-exit rate by decreasing the energy score of findings when they were supported by expected co-occurring findings. For aortic valve calcification, the contribution from atherosclerosis reduced its energy score below the first level's exit threshold (\Cref{fig:results-context}b). Without that interaction, the finding would have continued with further computation. With the Merlin VLM, energy reduction blocked 3.56\% of all findings from continuing. In fact, all of these blocked findings had negative advantage on average. To isolate the role of prior condition, we trained two variants separately: one without contextual interactions and another with only the prior condition. The prior condition improved classification performance, with mean AP increasing from 0.665 to 0.672. Our results demonstrate the value of integrating clinical context in adaptive inference to influence both predictions and early-exit decisions. 


\subsection{Ablation Study}

\begin{figure}[!t]
    \centering
    \includegraphics[width=\linewidth]{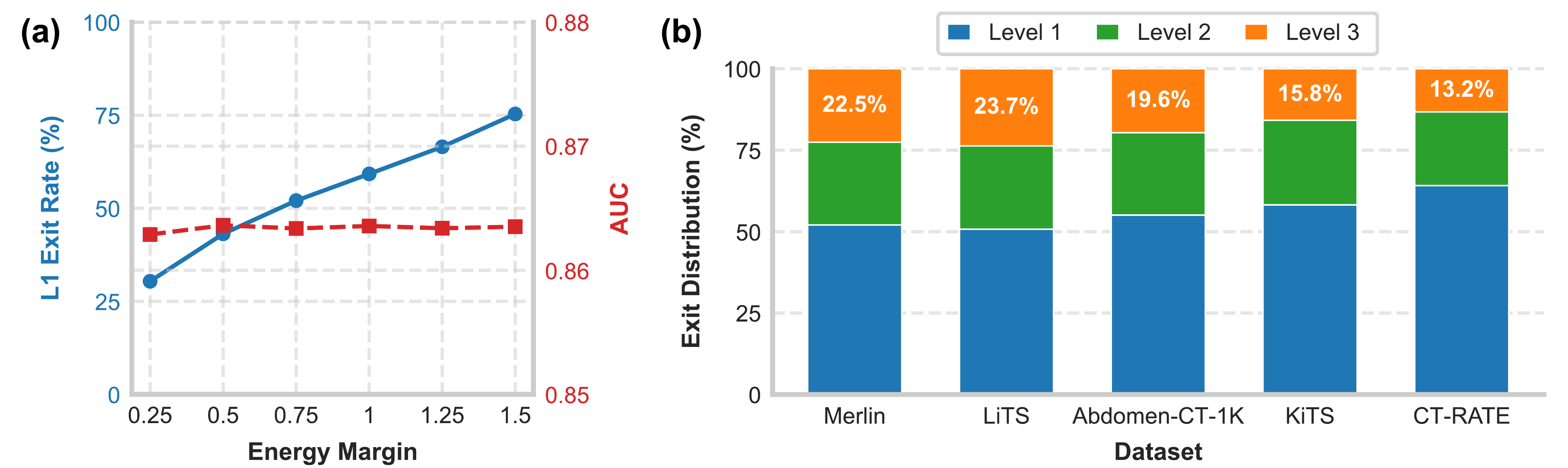}
    \caption{
        \textbf{(a)} Ablation study on the effect of energy margin.
        \textbf{(b)} Generalization of early-exit decisions under distributional shift.
    }
    \label{fig:results-ablation}
\end{figure}

\myparagraph{Energy Margin}
The energy margin determines the likelihood that a finding receives further computation (\Cref{fig:results-ablation}a). As $m$ increases from $0.25$ to $1.50$, the exit rate at the first level increases from 30.4\% to 75.3\%. However, overall classification performance does not meaningfully change across the margins.

\subsubsection{Class-Weighted Free Energy}
Reducing the contribution of the negative-class logit influenced the overall exit distribution. Compared to equal class weights (i.e., $\beta_0 = \beta_1 = 1$), setting $\beta_0 = 0.25$ reduced the early-exit rate from 82.7\% to 77.5\%, while classification performance remained comparable. This supports our analysis in~\Cref{sec:methods-energy}, which shows how class weights affect where free energy crosses the exit threshold.

\section{Conclusion} \label{sec:conclusion}

Radler extends medical VLMs from single-step prediction to deliberative energy-based inference, making the allocation of computational effort and the use of clinical context explicit. Learning which findings could benefit from refinement and actually realizing that benefit through further computation are distinct challenges. By modeling the expected benefit of continuing, RADLER captures more available positive advantage and preserves comparable classification performance relative to the full depth variant with fewer refinement steps per finding. Early-exit decisions also reflect the pathology burden of each CT study, and contextual interactions influence both early exiting and subsequent predictions. RADLER therefore improves the interpretability of medical VLMs through transparent deliberation. By making this process visible, RADLER can direct radiologists' attention towards predictions that required closer examination by the model.

\subsubsection{Limitations and Future Work}
Our work has several limitations. First, a reader study is required to validate whether RADLER improves clinical triage. Second, pooled visual embeddings limits spatial context and local, fine-grained features. Finally, generalizability of classification performance is limited. We intend to address these in future work.
\begin{credits}
\subsubsection{AI Disclosure}
The authors disclose assistance from OpenAI GPT-6.2 for proofreading and light copy-editing in accordance with conference guidelines. Original manuscript text was written by the authors. All revisions were reviewed and approved before submission.


\end{credits}

\bibliographystyle{splncs04}
\bibliography{refs}

@article{loshchilov2017decoupled,
  title={Decoupled weight decay regularization},
  author={Loshchilov, Ilya and Hutter, Frank},
  journal={arXiv preprint arXiv:1711.05101},
  year={2017}
}

@article{blankemeier2026merlin,
  title={Merlin: a computed tomography vision--language foundation model and dataset},
  author={Blankemeier, Louis and Kumar, Ashwin and Cohen, Joseph Paul and Liu, Jiaming and Liu, Longchao and Van Veen, Dave and Gardezi, Syed Jamal Safdar and Yu, Hongkun and Paschali, Magdalini and Chen, Zhihong and others},
  journal={Nature},
  volume={652},
  number={8112},
  pages={1318--1328},
  year={2026},
  publisher={Nature Publishing Group UK London}
}

@article{hamamci2026generalist,
  title={Generalist foundation models from a multimodal dataset for 3D computed tomography},
  author={Hamamci, Ibrahim Ethem and Er, Sezgin and Wang, Chenyu and Almas, Furkan and Simsek, Ayse Gulnihan and Esirgun, Sevval Nil and Dogan, Irem and Durugol, Omer Faruk and Hou, Benjamin and Shit, Suprosanna and others},
  journal={Nature Biomedical Engineering},
  pages={1--19},
  year={2026},
  publisher={Nature Publishing Group UK London}
}

@article{wald2025comprehensive,
  title={Comprehensive language-image pre-training for 3D medical image understanding},
  author={Wald, Tassilo and Hamamci, Ibrahim Ethem and Gao, Yuan and Bond-Taylor, Sam and Sharma, Harshita and Ilse, Maximilian and Lo, Cynthia and Melnichenko, Olesya and Schwaighofer, Anton and Codella, Noel CF and others},
  journal={arXiv preprint arXiv:2510.15042},
  year={2025}
}

@article{smith2025projected,
  title={Projected lifetime cancer risks from current computed tomography imaging},
  author={Smith-Bindman, Rebecca and Chu, Philip W and Azman Firdaus, Hana and Stewart, Carly and Malekhedayat, Matthew and Alber, Susan and Bolch, Wesley E and Mahendra, Malini and Berrington de Gonz{\'a}lez, Amy and Miglioretti, Diana L},
  journal={JAMA internal medicine},
  volume={185},
  number={6},
  pages={710--719},
  year={2025}
}

@article{udare2022radiologist,
  title={Radiologist productivity analytics: factors impacting abdominal pelvic CT exam reporting times},
  author={Udare, Amar and Agarwal, Minu and Dhindsa, Kiret and Alaref, Amer and Patlas, Michael and Alabousi, Abdullah and Kagoma, Yoan K and van der Pol, Christian B},
  journal={Journal of Digital Imaging},
  volume={35},
  number={2},
  pages={87--97},
  year={2022},
  publisher={Springer}
}

@article{zamani2026us,
  title={US Radiology Imaging and Workforce Volumes 2017-2024: An Analysis of 46.4 Million Imaging Examinations From 167 Radiology Facilities},
  author={Zamani, Haniyeh and Fruscello, Tom and Burleson, Judy and Bhargavan-Chatfield, Mythreyi and Davenport, Matthew S},
  journal={Journal of the American College of Radiology},
  volume={23},
  number={6},
  pages={1041--1048},
  year={2026},
  publisher={Elsevier}
}

@article{ashraf2023incidence,
  title={Incidence and factors associated with burnout in radiologists: a systematic review},
  author={Ashraf, Nader and Tahir, Muhammad Junaid and Saeed, Abdullah and Ghosheh, Mohammad J and Alsheikh, Tamara and Ahmed, Ali and Lee, Ka Yiu and Yousaf, Zohaib},
  journal={European Journal of Radiology Open},
  volume={11},
  pages={100530},
  year={2023},
  publisher={Elsevier}
}

@inproceedings{radford2021learning,
  title={Learning transferable visual models from natural language supervision},
  author={Radford, Alec and Kim, Jong Wook and Hallacy, Chris and Ramesh, Aditya and Goh, Gabriel and Agarwal, Sandhini and Sastry, Girish and Askell, Amanda and Mishkin, Pamela and Clark, Jack and others},
  booktitle={International conference on machine learning},
  pages={8748--8763},
  year={2021},
  organization={PmLR}
}

@book{kahneman2011thinking,
  title={Thinking, fast and slow},
  author={Kahneman, Daniel and Egan, Patrick and others},
  volume={1},
  number={0},
  year={2011},
  publisher={Farrar, straus and Giroux New York}
}

@article{van2017radiologists,
  title={How radiologists think: understanding fast and slow thought processing and how it can improve our teaching},
  author={van der Gijp, Anouk and Webb, Emily M and Naeger, David M},
  journal={Academic Radiology},
  volume={24},
  number={6},
  pages={768--771},
  year={2017},
  publisher={Elsevier}
}

@article{lecun2006tutorial,
  title={A tutorial on energy-based learning},
  author={LeCun, Yann and Chopra, Sumit and Hadsell, Raia and Ranzato, M and Huang, Fujie and others},
  journal={Predicting structured data},
  volume={1},
  number={0},
  year={2006}
}

@article{li2026bcp,
  title={Multi-label test-time adaptation with {B}ayesian conditional priors},
  author={Li, Qiru and Zhou, Ao and Jiang, Zhiwei and Cheng, Zifeng and Wang, Cong and Yin, Yafeng and Gu, Qing},
  journal={arXiv preprint arXiv:2606.12925},
  note={Proceedings of the 43rd International Conference on Machine Learning, PMLR 306},
  year={2026}
}

@article{liu2020energy,
  title={Energy-based out-of-distribution detection},
  author={Liu, Weitang and Wang, Xiaoyun and Owens, John and Li, Yixuan},
  journal={Advances in neural information processing systems},
  volume={33},
  pages={21464--21475},
  year={2020}
}

@article{gaube2021ai,
  title={Do as AI say: susceptibility in deployment of clinical decision-aids},
  author={Gaube, Susanne and Suresh, Harini and Raue, Martina and Merritt, Alexander and Berkowitz, Seth J and Lermer, Eva and Coughlin, Joseph F and Guttag, John V and Colak, Errol and Ghassemi, Marzyeh},
  journal={NPJ digital medicine},
  volume={4},
  number={1},
  pages={31},
  year={2021},
  publisher={Nature Publishing Group UK London}
}

@inproceedings{akbari2022lang,
  title={E-lang: Energy-based joint inferencing of super and swift language models},
  author={Akbari, Mohammad and Banitalebi-Dehkordi, Amin and Zhang, Yong},
  booktitle={Proceedings of the 60th Annual Meeting of the Association for Computational Linguistics (Volume 1: Long Papers)},
  pages={5229--5244},
  year={2022}
}

@article{zhou2020bert,
  title={Bert loses patience: Fast and robust inference with early exit},
  author={Zhou, Wangchunshu and Xu, Canwen and Ge, Tao and McAuley, Julian and Xu, Ke and Wei, Furu},
  journal={Advances in Neural Information Processing Systems},
  volume={33},
  pages={18330--18341},
  year={2020}
}

@inproceedings{gao2023f,
  title={F-pabee: Flexible-patience-based early exiting for single-label and multi-label text classification tasks},
  author={Gao, Xiangxiang and Zhu, Wei and Gao, Jiasheng and Yin, Congrui},
  booktitle={ICASSP 2023-2023 IEEE International Conference on Acoustics, Speech and Signal Processing (ICASSP)},
  pages={1--5},
  year={2023},
  organization={IEEE}
}

@article{chen2020label,
  title={Label co-occurrence learning with graph convolutional networks for multi-label chest x-ray image classification},
  author={Chen, Bingzhi and Li, Jinxing and Lu, Guangming and Yu, Hongbing and Zhang, David},
  journal={IEEE journal of biomedical and health informatics},
  volume={24},
  number={8},
  pages={2292--2302},
  year={2020},
  publisher={IEEE}
}

@inproceedings{chen2019multi,
  title={Multi-label image recognition with graph convolutional networks},
  author={Chen, Zhao-Min and Wei, Xiu-Shen and Wang, Peng and Guo, Yanwen},
  booktitle={2019 IEEE/CVF Conference on Computer Vision and Pattern Recognition (CVPR)},
  pages={5172--5181},
  year={2019},
  organization={IEEE}
}

@article{lecun2022path,
  title={A path towards autonomous machine intelligence},
  author={LeCun, Yann},
  journal={OpenReview},
  volume={62},
  number={1},
  pages={1--62},
  year={2022}
}

@article{gogineni2026c,
  title={C$^2${A}: Coupling Spatial Evidence with Clinical Priors via Co-occurrence Aware Class Attention for Multi-Label Chest X-Ray Classification},
  author={Gogineni, Akash and Shaik, Nagur Shareef and Mandava, Aasrith and Masood, Adnan and Ye, Dong Hye},
  journal={arXiv preprint arXiv:2608.09774},
  year={2026}
}

@article{ma2021abdomenct,
  title={Abdomenct-1k: Is abdominal organ segmentation a solved problem?},
  author={Ma, Jun and Zhang, Yao and Gu, Song and Zhu, Cheng and Ge, Cheng and Zhang, Yichi and An, Xingle and Wang, Congcong and Wang, Qiyuan and Liu, Xin and others},
  journal={IEEE transactions on pattern analysis and machine intelligence},
  volume={44},
  number={10},
  pages={6695--6714},
  year={2021},
  publisher={IEEE}
}

@article{bilic2023liver,
  title={The liver tumor segmentation benchmark (lits)},
  author={Bilic, Patrick and Christ, Patrick and Li, Hongwei Bran and Vorontsov, Eugene and Ben-Cohen, Avi and Kaissis, Georgios and Szeskin, Adi and Jacobs, Colin and Mamani, Gabriel Efrain Humpire and Chartrand, Gabriel and others},
  journal={Medical image analysis},
  volume={84},
  pages={102680},
  year={2023},
  publisher={Elsevier}
}

@article{heller2019kits19,
  title={The kits19 challenge data: 300 kidney tumor cases with clinical context, ct semantic segmentations, and surgical outcomes},
  author={Heller, Nicholas and Sathianathen, Niranjan and Kalapara, Arveen and Walczak, Edward and Moore, Keenan and Kaluzniak, Heather and Rosenberg, Joel and Blake, Paul and Rengel, Zachary and Oestreich, Makinna and others},
  journal={arXiv preprint arXiv:1904.00445},
  year={2019}
}

@article{cardoso2022monai,
  title={Monai: An open-source framework for deep learning in healthcare},
  author={Cardoso, M Jorge and Li, Wenqi and Brown, Richard and Ma, Nic and Kerfoot, Eric and Wang, Yiheng and Murrey, Benjamin and Myronenko, Andriy and Zhao, Can and Yang, Dong and others},
  journal={arXiv preprint arXiv:2211.02701},
  year={2022}
}

@article{graves2016adaptive,
  title={Adaptive computation time for recurrent neural networks},
  author={Graves, Alex},
  journal={arXiv preprint arXiv:1603.08983},
  year={2016}
}

@article{banino2021pondernet,
  title={Pondernet: Learning to ponder},
  author={Banino, Andrea and Balaguer, Jan and Blundell, Charles},
  journal={arXiv preprint arXiv:2107.05407},
  year={2021}
}

@article{huang2017multi,
  title={Multi-scale dense networks for resource efficient image classification},
  author={Huang, Gao and Chen, Danlu and Li, Tianhong and Wu, Felix and Van Der Maaten, Laurens and Weinberger, Kilian Q},
  journal={arXiv preprint arXiv:1703.09844},
  year={2017}
}

@inproceedings{xin2020deebert,
  title={DeeBERT: Dynamic early exiting for accelerating BERT inference},
  author={Xin, Ji and Tang, Raphael and Lee, Jaejun and Yu, Yaoliang and Lin, Jimmy},
  booktitle={Proceedings of the 58th annual meeting of the association for computational linguistics},
  pages={2246--2251},
  year={2020}
}

@inproceedings{yin2022vit,
  title={A-vit: Adaptive tokens for efficient vision transformer},
  author={Yin, Hongxu and Vahdat, Arash and Alvarez, Jose M and Mallya, Arun and Kautz, Jan and Molchanov, Pavlo},
  booktitle={2022 IEEE/CVF Conference on Computer Vision and Pattern Recognition (CVPR)},
  pages={10799--10808},
  year={2022},
  organization={IEEE}
}

@inproceedings{regol2024jointly,
  title={Jointly-learned exit and inference for a dynamic neural network},
  author={Regol, Florence and Chataoui, Joud and Coates, Mark},
  booktitle={International Conference on Learning Representations},
  volume={2024},
  pages={39518--39546},
  year={2024}
}

@article{kubaty2025rethinking,
  title={Rethinking Calibration for Early-Exit Neural Networks},
  author={Kubaty, Piotr and Szatkowski, Filip and Nalisnick, Eric and W{\u{A}}{\l}jcik, Bartosz and others},
  journal={arXiv preprint arXiv:2508.21495},
  year={2025}
}

@inproceedings{byun2026adaptive,
  title={Adaptive Inference for Medical Vision Transformers: Token Reduction or Early Exit?},
  author={Byun, Ji Young and Lee, Hyun Seo and Shuff, Jordan M and Shekhawat, Nakul S and Parikh, Kunal S and Chellappa, Rama},
  booktitle={Medical Imaging with Deep Learning},
  year={2026}
}

@article{bello2016neural,
  title={Neural combinatorial optimization with reinforcement learning},
  author={Bello, Irwan and Pham, Hieu and Le, Quoc V and Norouzi, Mohammad and Bengio, Samy},
  journal={arXiv preprint arXiv:1611.09940},
  year={2016}
}

@article{shazeer2020glu,
  title={Glu variants improve transformer},
  author={Shazeer, Noam},
  journal={arXiv preprint arXiv:2002.05202},
  year={2020}
}

@article{team2024gemma,
  title={Gemma 2: Improving open language models at a practical size},
  author={Team, Gemma and Riviere, Morgane and Pathak, Shreya and Sessa, Pier Giuseppe and Hardin, Cassidy and Bhupatiraju, Surya and Hussenot, L{\'e}onard and Mesnard, Thomas and Shahriari, Bobak and Ram{\'e}, Alexandre and others},
  journal={arXiv preprint arXiv:2408.00118},
  year={2024}
}

@inproceedings{doo2025trustworthy,
  title={Trustworthy Clinical Thinking in MLLMs: H ierarchical E nergy-based R easoning for interpretable ME dical S cans (HERMES)},
  author={Doo, Florence X and Han, Huiwen and Maron, Bradley A and Huang, Heng},
  booktitle={International Workshop on Agentic AI for Medicine},
  pages={239--248},
  year={2025},
  organization={Springer}
}

\end{document}